\documentclass[a4paper,aps,prd,onecolumn,preprintnumbers,nofootinbib]{revtex4}
\usepackage{amsmath,amssymb,graphics,epsfig,subfigure}
\usepackage{cases}
\usepackage{color}
\usepackage[colorlinks,
            linkcolor=blue,
            anchorcolor=blue,
            citecolor=green
            ]{hyperref}
\usepackage[colorlinks,linkcolor=blue,anchorcolor=blue,citecolor=green]{hyperref}

\begin{document}
\renewcommand{\baselinestretch}{1.3}

\title{Black Hole Optical Expansion Induced by Nonmetricity in Mimetic Eddington-Inspired Born-Infeld Gravity}

\author{Zi-Chao Lin$^a$$^b$,
        Hao Yu$^a$$^b$, Jin Li$^a$$^b$\footnote{cqujinli1983@cqu.edu.cn, corresponding author}}

\affiliation{$^{a}$College of Physics, Chongqing University, Chongqing 401331, China\\$^{b}$Department of Physics and Chongqing Key Laboratory for Strongly Coupled Physics, Chongqing University, Chongqing 401331, China}

\begin{abstract}
In Eddington-inspired Born-Infeld (EiBI) gravity, the expansion of the black hole shadow serves as an observational signature of nonmetricity. In the standard EiBI formulation, however, this effect requires external matter sources, vanishing for astrophysically realistic neutral vacuum black holes. Here, we show that mimetic EiBI gravity sustains a nontrivial affine structure in vacuum, enabling the nonmetricity-induced expansion around neutral black holes. Within the low-curvature approximation, the leading Born-Infeld corrections was found. We demonstrate that the coupling between matter fields and the affine connection modifies particle trajectories, resulting in an outward displacement of the circular orbits and an overall expansion of the optical appearance. Numerical ray-tracing with thin-disk emission models reveals that this coupling shifts both the light ring and the innermost stable circular orbit outward, producing an overall enlargement of the shadow that persists across different disk cutoffs. Using 12 supermassive black hole candidates, we forecast the sensitivity limits for the EHT, ngEHT, and BHEX, yielding a detectable upper bound of $M_{\text{BI}}^{~}\lesssim10^{-30}_{~}\,\text{TeV}$. This threshold lies roughly 12 orders of magnitude below collider constraints, indicating that the effect is unlikely to be resolved by the horizon-scale observations within the present parameter space.
\end{abstract}



\maketitle

\section{Introduction}

General Relativity (GR) provides an exceptionally accurate geometric description of gravitation and has been extensively verified across a wide range of scales. In addition to precision tests in the Solar System~\cite{Will:2014kxa}, recent horizon-scale observations of black holes~\cite{EventHorizonTelescope:2019pgp,EventHorizonTelescope:2022wkp} and direct detections of gravitational waves from compact binary coalescences~\cite{LIGOScientific:2016aoc,LIGOScientific:2017vwq} have reinforced its robust validity in the strong-field regime. Despite its remarkable successes, GR faces fundamental challenges, including the inevitability of spacetime singularities in gravitational collapse~\cite{Penrose:1964wq} and early cosmology~\cite{Hawking:1970zqf}, as well as the long-standing puzzles of dark matter and dark energy~\cite{Planck:2018vyg}. Furthermore, GR lacks a consistent, renormalizable quantum formulation~\cite{Carlip:2001wq}. These profound issues strongly motivate the exploration of modified theories of gravity~\cite{Brans:1961sx,Jacobson:2000xp,Bekenstein:2004ne,Horava:2009uw,Nicolis:2008in,Dvali:2000hr,Clifton:2011jh,Berti:2015itd}, particularly in the strong-field and high-curvature regimes where departures from GR are expected to become prominent.

Among the various extensions of GR, Eddington-inspired Born-Infeld (EiBI) gravity has emerged as a particularly compelling nonlinear theory formulated within the Palatini (or metric-affine) framework~\cite{Vollick:2003qp,Banados:2010ix}. Drawing inspiration from Born-Infeld nonlinear electrodynamics~\cite{Born:1934gh} and Eddington's purely affine proposal, the theory treats the spacetime metric and the affine connection as independent geometric variables, incorporating a determinantal action that naturally imposes an upper bound on curvature. In the low-curvature limit, EiBI gravity smoothly reproduces standard GR, whereas nonlinear modifications become dominant in strong-field and high-density regimes. These corrections have been shown to alter the dynamics of the early Universe~\cite{Scargill:2012kg,Cho:2012vg}, modify the internal structure of compact stars~\cite{Pani:2011mg}, and potentially resolve both initial cosmological and gravitational collapse singularities~\cite{Banados:2010ix,Scargill:2012kg,Pani:2011mg,Capozziello:2011et}.

These modifications fundamentally stem from the nonlinear coupling between matter and the affine geometry~\cite{BeltranJimenez:2017doy}, which is parameterized by the characteristic Born-Infeld scale $M_{\text{BI}}$. In the limit $M_{\text{BI}} \to \infty$, the nonlinear corrections vanish and the standard GR is restored, whereas smaller values of $M_{\text{BI}}$ push the onset of these modifications toward lower-curvature regimes. In other words, $M_{\text{BI}}$ sets the intermediate energy scale for ultraviolet modifications prior to reaching the quantum gravity regime, characterized by the Planck mass $M_{\text{Pl}}$. Observational imprints in the strong-field regime therefore offer a unique avenue to probe the energy scale at which the physical affine geometry deviates from Riemannian geometry.

Recent studies have revealed that nonminimal matter-connection couplings can directly alter test particle trajectories~\cite{Heisenberg:2023lru,Heisenberg:2026ess}, inducing an overall enlargement of the black hole shadow and its optical appearance~\cite{Lin:2026nfm}. This expansion can therefore serve as a distinctive observational signature of nonmetricity, providing a direct means to constrain the Born-Infeld scale. In the standard formulation of EiBI gravity, however, the vacuum field equations reduce to those of GR with an effective cosmological constant. As a result, nonmetricity is strictly confined to matter-filled regions, precluding any test of the theory using astrophysical vacuum black holes. Furthermore, the physical manifestations of the affine structure depend sensitively on how matter couples to the connection. These limitations strongly motivate extensions of EiBI gravity that can sustain a nontrivial affine structure in vacuum and render its observational signatures accessible.

Mimetic EiBI gravity~\cite{Bouhmadi-Lopez:2017lbx} overcomes this limitation by merging the metric-affine formulation of EiBI gravity with the mimetic parameterization~\cite{Chamseddine:2013kea} of the spacetime metric. Within this framework, the mimetic degree of freedom behaves as an effective matter component, enabling the theory to support nontrivial vacuum geometries even in the absence of external matter fields~\cite{Chen:2017ify}. Consequently, the affine connection retains its nontrivial degrees of freedom in vacuum, providing a natural setting to investigate nonmetricity effects around astrophysical black holes. Utilizing this vacuum background, we demonstrate that the nonmetricity-induced expansion reported in Ref.~\cite{Lin:2026nfm} naturally arises around neutral black holes, without invoking electric charges or background electromagnetic fields. We systematically derive the modified ray dynamics within this metric-affine geometry and investigate its observable imprints on the optical appearance of the black hole.

The remainder of this paper is organized as follows. In Sec.~\ref{sec2}, we review the mimetic formalism and derive analytical metric solutions within the low-curvature expansion. In Sec.~\ref{sec3}, we introduce a representative matter-connection coupling to illustrate the effects of nonmetricity on affine particle dynamics. Sec.~\ref{sec4} investigates the corresponding modifications to null and timelike circular orbits. In Sec.~\ref{sec5}, we employ numerical ray-tracing techniques to demonstrate the overall expansion of the black hole shadow and estimate the range of the Born-Infeld scale that could be probed by the EHT, ngEHT, and BHEX. Finally, Sec.~\ref{sec6} presents our conclusions and discussion.

\section{Vacuum black hole solution in the low-curvature expansion}\label{sec2}

We start by reviewing the vacuum black hole solution in the mimetic EiBI theory. The gravitational part of the EiBI action is given by~\cite{Vollick:2003qp,Banados:2010ix}
\begin{equation}
	S_{g}^{~}=M_{\text{BI}}^{2}M_{\text{pl}}^{2}\!\int\!\text{d}^{4}_{~}x\Big(\sqrt{-|g_{\mu\nu}^{~}\!+M_{\text{BI}}^{-2}R_{\mu\nu}^{~}(\Gamma)|}-\lambda\sqrt{-|g|}\Big).
\end{equation}
In the theory, the affine connection $\Gamma$ is independent of the spacetime metric $g$. Thus, the field equations can be decomposed into two parts, i.e., 
\begin{equation}\label{feq1}
	\delta_{\alpha}^{\nu}\nabla_{\beta}^{(\Gamma)}\big[\sqrt{-|q|}(q^{-1}_{~})^{\mu\beta}_{~}\big]-\nabla_{\alpha}^{(\Gamma)}\big[\sqrt{-|q|}(q^{-1}_{~})^{\mu\nu}_{~}\big]=\Delta^{\mu\nu}_{\alpha}
\end{equation}
for the affine connection, and
\begin{equation}\label{feq2}
	\frac{\sqrt{-|q|}}{\sqrt{-|g|}}(q^{-1}_{~})^{\mu\nu}_{~}-\lambda g^{\mu\nu}_{~}=-\frac{1}{M_{\text{BI}}^{2}M_{\text{pl}}^{2}}T^{\mu\nu}_{~}
\end{equation}
for the spacetime metric. Here, the hypermomentum and the affine (auxiliary) metric are respectively defined by
\begin{equation}\label{qd1}
	\Delta^{\mu\nu}_{\lambda}=\frac{2}{M_{\text{pl}}^{2}}\frac{\delta \mathcal{L}_{m}^{~}}{\delta \Gamma^{\lambda}_{\mu\nu}}|_{g_{\mu\nu}^{~}}~~~~~\text{and} ~~~~~q_{\mu\nu}^{~}=g_{\mu\nu}^{~}\!+M_{\text{BI}}^{-2}R_{\mu\nu}^{~}.
\end{equation}
From Eq.~\eqref{feq1}, we know that $q_{\mu\nu}^{~}$ is compatible with the affine connection, when the matter field is decoupled from the affine connection. In most cases, the hypermomentum is nonvanishing, so the affine metric $q_{\mu\nu}^{~}$ of the theory needs to be redefined. The correction is expected to be scaled by $M_{\text{BI}}^{~}$, thus we can define $q_{\mu\nu}^{~}$ as the affine metric for the first few orders of approximation.
A remarkable feature of the theory is that, when the matter field vanishes, the two metrics exactly coincide with each other, meaning that the theory gains metricity in vacuum.

Indeed, the theory has a conformal invariance under the parameterization of the spacetime metric~\cite{Bouhmadi-Lopez:2017lbx,Chen:2017ify}
\begin{equation}\label{gP1}
	g_{\mu\nu}^{~}=(\tilde{g}_{~}^{\alpha\beta}\nabla_{\alpha}^{(\Gamma)}\phi\nabla_{\beta}^{(\Gamma)}\phi)\tilde{g}_{\mu\nu}^{~}=P\tilde{g}_{\mu\nu}^{~},
\end{equation}
where the conformal scalar field $\phi$ and the affine metric $\tilde{g}_{\mu\nu}^{~}$ are independent variables. In this mimetic formalism, the resulting field equations take the form
\begin{subequations}\label{feq3}
	\begin{eqnarray}
		\nabla _{\mu }^{(\Gamma)}(\mathcal{F}^{\alpha \beta }_{~} g_{\alpha \beta }^{~} g^{\mu \nu }_{~} \partial_{\nu}^{~} \phi)
		\!&\!=\!&\!
		0,\label{feq3-1}\\
		\mathcal{F}^{\mu \nu }_{~}-\mathcal{F}^{\alpha \beta }_{~}g_{\alpha \beta }^{~} g^{\mu \rho }_{~} g^{\nu \sigma }_{~}  \partial_{\rho}^{~} \phi \partial_{\sigma}^{~} \phi
		\!&\!=\!&\!
		0,\label{feq3-2}\\
		-\nabla _{\alpha }^{(\Gamma) }\big[\sqrt{-|q|}\left(q^{-1}_{~}\right)^{\mu \nu }_{~}\big]+\delta _{\alpha }^{\nu }\nabla _{\beta }^{(\Gamma) }\big[\sqrt{-|q|}\left(q^{-1}_{~}\right)^{\mu \beta }_{~}\big]
		\!&\!=\!&\!
		\Delta _{\alpha }^{\mu \nu },\label{feq3-3}
	\end{eqnarray}
\end{subequations}
where we have defined
\begin{equation}
	\mathcal{F}^{\mu \nu }_{~}=\frac{\sqrt{-|q|}}{\sqrt{-|g|}}\left(q^{-1}_{~}\right)^{\mu \nu }_{~}-\lambda  g^{\mu \nu }_{~}+\frac{1}{M_{\text{BI}}^2 M_{\text{pl}}^2}T^{\mu \nu }_{~}.
\end{equation}
This framework extends the original EiBI theory into the mimetic formalism (i.e., mimetic EiBI theory), where the introduced conformal scalar field plays the role of an effective matter field in the field equations. This ensures that the affine structure of the theory has nonmetricity even in vacuum. In the following, we will discuss the coupling between bosons and the affine connection within this framework, revealing the impact of nonmetricity on particle trajectories.

The spacetime metric of a static, spherically symmetric vacuum spacetime can be written as
\begin{equation}\label{gmetric1}
	\text{d}s_g^2=g_{\mu \nu }^{~}\text{d}x^{\mu }_{~} \text{d}x^{\nu }_{~} =-\psi(r)^{2}_{~}f(r)\text{dt}^2_{~}+\frac{1}{f(r)}\text{d}r^{2}_{~}+r^2_{~}\text{d$\Omega $}^2_{~},
\end{equation}
where $\text{d$\Omega $}^2=\text{d}\theta^2_{~}+\sin^2_{~}\theta\,\text{d}\varphi^2_{~}$. The conformal scalar field $\phi$ can be determined from the constraint $g^{\mu\nu}_{~}\partial_{\mu}^{~}\phi\partial_{\nu}^{~}\phi=-1$, which  follows directly from Eq.~\eqref{gP1}. Under the metric ansatz~\eqref{gmetric1}, the conformal scalar field is then given by
\begin{equation}
	\left(\partial_{r}^{~} \phi\right)^2_{~}=\frac{1}{f}.
\end{equation}
Using this result, the components of the affine metric $q_{\mu\nu}^{~}$ are determined in terms of the spacetime metric through Eq.~\eqref{feq3-2} as
\begin{subequations}
	\begin{eqnarray}
		q_{\varphi\varphi}^{~}
		\!\!&\!=\!&\!\!
		q_{\theta\theta}^{~}\sin^{2}_{~}\theta,\\
		\psi f\sqrt{q_{rr}^{~}}\,q_{\theta\theta}^{~}
		\!\!&\!=\!&\!\!
		\lambda\sqrt{-q_{tt}^{~}}\,r^{2}_{~},\\
		\sqrt{-q_{tt}^{~}}\sqrt{q_{rr}^{~}}
		\!\!&\!=\!&\!\!
		\lambda\psi.
	\end{eqnarray}
\end{subequations}
One can verify that only one independent component remains in $q_{\mu\nu}^{~}$. In the absence of the effective cosmological constant, we assume
\begin{equation}
	\text{d}s_q^2=q_{\mu \nu }^{~}\text{d}x^{\mu }_{~} \text{d}x^{\nu }_{~}=-\Psi(r)^{2}_{~}f(r)h(r)\text{d}t^{2}_{~}+\frac{1}{f(r)h(r)}\text{d}r^{2}_{~}+h(r)r^{2}_{~}\text{d}\Omega^{2}_{~}.
\end{equation}
 The functions $h(r)$, $f(r)$, and $\Psi(r)$ can be solved through Eq.~\eqref{qd1}. To simplify the calculation, we perform the coordinate transformation
 \begin{equation}
 	\Big(\frac{\text{d}x}{\text{d}r}\Big)^{2}_{~}=\frac{F(x)}{f(r)h(r)}~~~\text{and}~~~x^{2}_{~}=h(r)r^{2}_{~}.
 \end{equation}
Under this transformation, the metrics in the $(t,x,\theta,\varphi)$ coordinate system  can be expressed as
 \begin{subequations}
 	\begin{eqnarray}
 		\text{d}s_g^2
 		\!\!&\!=\!&\!\!
 		-\frac{H(x)^{2}_{~}F(x)}{h(x)}\text{d}t^2_{~}+\frac{h(x)}{F(x)}\text{d}x^{2}_{~}+\frac{1}{h(x)}x^{2}_{~}\text{d$\Omega $}^2_{~},\\
 		\text{d}s_q^2
 		\!\!&\!=\!&\!\!
 		-H(x)^{2}_{~}F(x)\text{d}t^2_{~}+\frac{1}{F(x)}\text{d}x^{2}_{~}+x^{2}_{~}\text{d$\Omega $}^2_{~},
 	\end{eqnarray}
 \end{subequations}
where we have defined $H(x)^{2}_{~}=\Psi(r)^{2}_{~}f(r)h(r)/F(x)$. Substituting them into the definition~\eqref{qd1} of $q_{\mu\nu}$, we finally arrive at the following constraints (see also Ref.~\cite{Chen:2017ify}):
 \begin{subequations}
 	\begin{eqnarray}
 		F(x)
 		\!\!&\!=\!&\!\!
 		1+\frac{c_{1}^{~}}{x}-\frac{M_{\text{BI}}^{2}}{2x}\int\Big(h(x)+\frac{1}{h(x)}\Big)x^{2}_{~}\text{d}x\\
 		\tilde{H}(x)	
 		\!\!&\! \equiv\!&\!\!
 	H(x)^{2}_{~}=c_{2}^{~}\exp\Big[M_{\text{BI}}^{2}\int\Big(\frac{1}{h(x)}-h(x)\Big)\frac{x}{F(x)}\text{d}x\Big],\\
 		\frac{h'(x)}{h(x)}
 		\!\!&\!=\!&\!\!
 		\frac{1-h(x)^{2}_{~}}{3+h(x)^{2}_{~}}\Big(1+3F(x)-M_{\text{BI}}^{2}x^{2}_{~}\frac{h(x)^{2}_{~}+2h(x)-3}{h(x)}\Big)\frac{1}{xF(x)},\label{mconstraint3}
 	\end{eqnarray}
 \end{subequations}
where the prime denotes the derivative with respect to $x$.

These equations are usually analytically intractable. In this paper, we are interested in the nontrivial contributions to the spacetime metric from nonmetricity beyond the scale $M_{\text{BI}}^{~}$. Since the corrections to the spacetime metric are small below this scale, it is convenient to expand these functions in powers of the small parameter $\epsilon\sim\frac{1}{M_{\text{BI}}^{2}r^{2}_{~}}$ to show the transition of the spacetime metric from the low-curvature regime to the high-curvature regime. A comparison between the spacetime and affine metrics reveals that for $h(r)=1$, both nonmetricity and the contribution of the mimetic scalar field vanish, thereby recovering GR. Therefore, we set $h_{0}^{~}=1$, which is indeed the leading-order solution to Eq.~\eqref{mconstraint3}.  At this order, the coordinate transformation naturally reduces to the identity mapping, i.e., $x_{0}^{~}(r)=r$. The leading-order solutions for the remaining functions are then given by
\begin{equation}
	F_{0}^{~}=1+\frac{c_{1}^{~}}{r}~~~\text{and}~~~\tilde{H}_{0}^{~}=c_{2}^{~}.
\end{equation}
To match the standard Schwarzschild solution in GR, we set $c_{1}^{~}=-2GM$ and $c_{2}^{~}=1$. In the $(t,x,\theta,\varphi)$ coordinate system, the first-order correction $h_1$ to $h=h_{0}^{~}+h_{1}^{~}+h_{2}^{~}+\mathcal{O}(\epsilon^{3}_{~})$ satisfies
\begin{equation}\label{lpe1}
	2\partial_{r}^{~}h_{1}^{~}=-\Big(\frac{6}{r}+\frac{2}{rF_{0}^{~}}\Big)h_{1}^{~}+\frac{4M_{\text{BI}}^{2}r^{2}_{~}}{rF_{0}^{~}}h_{1}^{2}.
\end{equation}
At large distances ($\delta=2GM/r\ll1$), the solution for $h_{1}^{~}$ can be expressed as
\begin{equation}
	h_{1}^{~}=\frac{1}{M_{\text{BI}}^{2}r^{2}_{~}}\frac{2GM}{r}\Big[1-\frac{r-2GM}{2GM}\Big(\log\big|\frac{r}{r-2GM}\big|\Big)^{-1}_{~}\Big]=\frac{1}{M_{\text{BI}}^{2}r^{2}_{~}}\Big[1-\frac{2GM}{3r}-\frac{2G^{2}_{~}M^{2}_{~}}{9r^{2}_{~}}+\mathcal{O}(\delta^{3}_{~})\Big].
\end{equation}
The first-order corrections to $F$ and $\tilde{H}$ are given by
\begin{subequations}\label{lpe2}
	\begin{eqnarray}
		F_{1}^{~}
		\!\!&\!=\!&\!\!
		\frac{GM}{r}h_{1}^{~}+\frac{M_{\text{BI}}^{2}}{2r}\int r^{2}_{~}h_{1}^{2}\text{d}r,\\
		\tilde{H}_{1}^{~}
		\!\!&\!=\!&\!\!
		-2M_{\text{BI}}^{2}\int\Big(\frac{1}{2}h_{2}^{~}+h_{1}^{2}+rh_{1}^{~}\partial_{r}^{~}h_{1}^{~}\Big)\frac{r}{F_{0}^{~}}\text{d}r.
	\end{eqnarray}
\end{subequations}
Note that, in contrast to $\tilde{H}_{1}^{~}$, the contributions of the second-order correction $h_{2}^{~}$ to $F_{1}^{~}$ completely drop out. Consequently, in the $\delta$-expansion, the linear perturbations are given by
\begin{subequations}
	\begin{eqnarray}
		F_{1}^{~}
		\!\!&\!=\!&\!\!
		\frac{1}{M_{\text{BI}}^{2}r^{2}_{~}}\Big[-\frac{1}{2}+\frac{4GM}{3r}-\frac{2G^{2}_{~}M^{2}_{~}}{3r^{2}_{~}}+\mathcal{O}(\delta^{3}_{~})\Big],\\
		\tilde{H}_{1}^{~}
		\!\!&\!=\!&\!\!
		\frac{1}{M_{\text{BI}}^{2}r^{2}_{~}}\Big[-\frac{11}{15}+\frac{2248GM}{3105r}+\frac{47287G^{2}_{~}M^{2}_{~}}{40365r^{2}_{~}}+\mathcal{O}(\delta^{3}_{~})\Big].
	\end{eqnarray}
\end{subequations}
The solution for the second-order correction reads 
\begin{equation}
	h_{2}^{~}=\frac{1}{M_{\text{BI}}^{4}r^{4}_{~}}\Big[\frac{8}{15}+\frac{1144GM}{1035r}+\frac{13804G^{2}_{~}M^{2}_{~}}{40365r^{2}_{~}}+\mathcal{O}(\delta^{3}_{~})\Big],
\end{equation}
which is obtained by solving the following perturbation equation
\begin{equation}\label{lpe3}
	\partial_{r}^{~}h_{2}^{~}=\frac{4}{3r}\Big(4-\frac{2}{3F_{0}^{~}}+\frac{1}{F_{0}^{~}}\Big)h_{1}^{2}+\frac{8}{3rF_{0}^{2}}h_{1}^{~}F_{1}^{~}+\frac{8M_{\text{BI}}^{2}r^{2}_{~}}{3rF_{0}^{~}}\Big(h_{1}^{~}h_{2}^{~}-2h_{1}^{3}-\frac{1}{F_{0}^{~}}h_{1}^{3}\Big).
\end{equation}
Using these results, we can further obtain the expansions of both metric components in the $(t,r,\theta,\varphi)$ coordinate system as follows:
\begin{subequations}\label{gqmetric1}
	\begin{eqnarray}
		g_{tt}^{~}
		\!\!&\!=\!&\!\!
		-\Big(1-\frac{2GM}{r}\Big)+\frac{1}{M_{\text{BI}}^{2}r^{2}_{~}}\Big[\frac{67}{30}-\frac{19222GM}{3105r}-\frac{82921G^{2}_{~}M^{2}_{~}}{40365r^{2}_{~}}+\mathcal{O}(\delta^{3}_{~})\Big]+\mathcal{O}(\epsilon^{2}_{~}),\\
		g_{rr}^{~}
		\!\!&\!=\!&\!\!
		\Big(1-\frac{2GM}{r}\Big)^{-1}_{~}+\frac{1}{M_{\text{BI}}^{2}r^{2}_{~}}\Big[\frac{1}{2}+\frac{4GM}{3r}-\frac{28G^{2}_{~}M^{2}_{~}}{9r^{2}_{~}}+\mathcal{O}(\delta^{3}_{~})\Big]+\mathcal{O}(\epsilon^{2}_{~}),\\
		q_{tt}^{~}
		\!\!&\!=\!&\!\!
		-\Big(1-\frac{2GM}{r}\Big)+\frac{1}{M_{\text{BI}}^{2}r^{2}_{~}}\Big[\frac{37}{30}-\frac{10942GM}{3105r}-\frac{38071G^{2}_{~}M^{2}_{~}}{40365r^{2}_{~}}+\mathcal{O}(\delta^{3}_{~})\Big]+\mathcal{O}(\epsilon^{2}_{~}),\\
		q_{rr}^{~}
		\!\!&\!=\!&\!\!
		\Big(1-\frac{2GM}{r}\Big)^{-1}_{~}+\frac{1}{M_{\text{BI}}^{2}r^{2}_{~}}\Big[-\frac{1}{2}+\frac{2G^{2}_{~}M^{2}_{~}}{3r^{2}_{~}}+\mathcal{O}(\delta^{3}_{~})\Big]+\mathcal{O}(\epsilon^{2}_{~}),\\
		q_{\theta\theta}^{~}
		\!\!&\!=\!&\!\!
		\frac{q_{\varphi\varphi}}{\sin^{2}_{~}\theta}=r^{2}_{~}+\frac{1}{M_{\text{BI}}^{2}}\Big[1-\frac{2GM}{3r}-\frac{2G^{2}_{~}M^{2}_{~}}{9r^{2}_{~}}+\mathcal{O}(\delta^{3}_{~})\Big]+\mathcal{O}(\epsilon^{2}_{~}).
	\end{eqnarray}
\end{subequations}
At leading order, the two metrics coincide ($g_{\mu\nu}^{(0)}=q_{\mu\nu}^{(0)}$), reproducing the standard Schwarzschild black hole. At first order, nonmetricity introduces a correction to the metric which, as shown below, behaves as an effective charge of the black hole. Indeed, in addition to modifying the background geometry, nonmetricity induces further distinct signatures  in black hole physics. In the subsequent section, we investigate the coupling of matter to the affine connection and examine its observable imprint on the black hole shadow. To this end, we numerically solve Eqs.~\eqref{lpe1}, \eqref{lpe2}, and \eqref{lpe3} without relying on the $\delta$-expansion, thereby ensuring high accuracy of the solutions in the near-horizon region.

\section{Matter-connection coupling and affine particle dynamics}\label{sec3}

In this section, we investigate the propagation of a test scalar field in the metric-affine framework. We neglect the backreaction of the scalar field, so that its hypermomentum does not violate the compatibility of the affine connection with the affine metric. As a representative model for matter-connection coupling, we consider a scalar field described by the Wentzel-Kramers-Brillouin (WKB) form, $\Phi(x)=A(x)e^{iS(x)/\hbar}_{~}$, and adopt the following minimal generalization of the standard matter action:
\begin{equation}
	S_{\Phi}^{~}(\Phi,q,g)=-\frac{1}{2}\int\text{d}^{4}_{~}x\sqrt{-g}\big(Q^{\mu\nu}_{~}\partial_{\mu}^{~}\Phi\partial_{\nu}^{~}\Phi+m^{2}_{~}\Phi^{2}_{~}\big),
\end{equation}
where the affine connection is coupled to the scalar field through $Q^{\mu\nu}_{~}=g^{\mu\alpha}_{~}g^{\nu\beta}_{~}q_{\alpha\beta}^{~}$. Since the affine connection is compatible with the affine metric, it is convenient to define the scalar $\mathcal{F}=\sqrt{-g}/\sqrt{-q}$. Under a variation of the scalar field, the boundary term takes the form
\begin{equation}
	\delta S_{\Phi}^{\text{boundary}}=-\int\text{d}^{4}_{~}x\sqrt{-q}\nabla_{\mu}^{(\Gamma)}[\mathcal{F}Q^{\mu\nu}_{~}(\nabla_{\nu}^{(\Gamma)}\Phi)\delta\Phi].
\end{equation}
This boundary term vanishes by imposing the standard condition $\delta\Phi|_{\partial\mathcal{M}}^{~}=0$. Consequently, the equation of motion for the scalar field reads
\begin{equation}
	\frac{1}{\mathcal{F}}\nabla_{\mu}^{(\Gamma)}(\mathcal{F}Q^{\mu\nu}_{~}\nabla_{\nu}^{(\Gamma)}\Phi)-m^{2}_{~}\Phi=0.
\end{equation}
Expanding the covariant derivatives, we can equivalently cast this into the form
\begin{equation}
	Q^{\mu\nu}_{~}\nabla_{\mu}^{(\Gamma)}\nabla_{\nu}^{(\Gamma)}\Phi+(\nabla_{\mu}^{(\Gamma)}Q^{\mu\nu}_{~}+Q^{\mu\nu}_{~}\nabla_{\mu}^{(\Gamma)}\ln \mathcal{F})\nabla_{\nu}^{(\Gamma)}\Phi-m^{2}_{~}\Phi=0.
\end{equation}
Thus, the WKB expansion~\cite{Wentzel:1926aor,Kramers:1926njj,Brillouin:1926blg} yields the following modified Hamilton-Jacobi equation at the leading order $\sim\hbar^{0}_{~}$,
\begin{equation}~\label{HJe1}
	Q^{\mu\nu}_{~}p_{\mu}^{~}p_{\nu}^{~}+m^{2}_{~}=0.
\end{equation}
The corresponding effective Hamiltonian is given by
\begin{equation}
	\mathcal{H}(x,p)=\frac{1}{2}(Q^{\mu\nu}_{~}p_{\mu}^{~}p_{\nu}^{~}+m^{2}_{~}).
\end{equation}
Hamilton's canonical equations then read
\begin{equation}\label{He1}
	\frac{\text{d}x^{\mu}_{~}}{\text{d}\lambda}=\frac{\partial \mathcal{H}}{\partial p_{\mu}^{~}}~~~\text{and}~~~\frac{\text{d}p_{\mu}^{~}}{\text{d}\lambda}=-\frac{\partial \mathcal{H}}{\partial x^{\mu}_{~}}\,,
\end{equation}
where $\lambda$ is the affine parameter along the particle trajectory. From the first equation, the tangent vector to the trajectory is identified as
\begin{equation}\label{vpt1}
	\frac{\text{d}x^{\mu}_{~}}{\text{d}\lambda}=Q^{\mu\alpha}_{~}p_{\alpha}^{~}=v^{\mu}_{~}.
\end{equation}
Importantly, the relation between the tangent vector $v^{\mu}_{~}$
and the canonical momentum covector $p_{\mu}=\partial_{\mu} S$ deviates from the standard metric duality. Therefore, the second Hamilton equation in Eq.~\eqref{He1} governs the nontrivial evolution of the momentum:
\begin{equation}
	\frac{\text{d}p_{\mu}^{~}}{\text{d}\lambda}=-\frac{1}{2}(\partial_{\mu}^{~}Q^{\alpha\beta}_{~})p_{\alpha}^{~}p_{\beta}^{~}.
\end{equation}
In the covariant form, it can be rewritten as
\begin{equation}\label{cfv1}
	v^{\alpha}_{~}\nabla_{\alpha}^{(\Gamma)}p_{\mu}^{~}=-\frac{1}{2}(\nabla_{\mu}^{(\Gamma)}Q^{\alpha\beta}_{~})p_{\alpha}^{~}p_{\beta}^{~}.
\end{equation}
Alternatively, this equation can be derived by applying the covariant derivative $\nabla_{\mu}^{(\Gamma)}$ on the modified Hamilton-Jacobi equation~\eqref{HJe1}. Note that because $Q^{\mu\nu}_{~}$ does not coincide with the inverse affine metric $(q^{-1}_{~})^{\mu\nu}_{~}$, the right-hand side is nonvanishing in general. 

Recalling that, in EiBI-like gravity, the affine metric $q$ is related to the spacetime metric $g$ through Eq.~\eqref{qd1}, we have
\begin{equation}
	\nabla_{\rho}^{(\Gamma)}g^{\mu\nu}_{~}=-\frac{1}{M_{\text{BI}}^{2}}g^{\mu\alpha}_{~}g^{\nu\beta}_{~}\nabla_{\rho}^{(\Gamma)}R_{\alpha\beta}^{~}.
\end{equation}
Substituting this relation into Eq.~\eqref{cfv1}, the equation of motion reduces to
\begin{equation}
	v^{\alpha}_{~}\nabla_{\alpha}^{(\Gamma)}p_{\mu}^{~}=\frac{1}{M_{\text{BI}}^{2}}v^{\alpha}_{~}p^{\beta}_{~}\nabla_{\mu}^{(\Gamma)}R_{\alpha\beta}^{~}.
\end{equation}
Taking into account the explicit form of the directional covariant derivative,
\begin{equation}
	v^{\alpha}_{~}\nabla_{\alpha}^{(\Gamma)}p_{\mu}^{~}=\frac{\text{d}p_{\mu}^{~}}{\text{d}\lambda}-v^{\alpha}_{~}\Gamma^{\beta}_{\alpha\mu}p_{\beta}^{~},
\end{equation}
we obtain the equation of motion
\begin{equation}\label{dp1}
	\frac{\text{d}p_{\mu}^{~}}{\text{d}\lambda}=v^{\alpha}_{~}\Gamma^{\beta}_{\alpha\mu}p_{\beta}^{~}-v^{\alpha}_{~}p^{\beta}_{~}\nabla_{\mu}^{(\Gamma)}g_{\alpha\beta}^{~}.
\end{equation}
Here, the second term directly encodes the nonmetricity associated with the spacetime metric. Within our mimetic framework, this nonmetricity enters at first order $\sim\epsilon$. Consequently, expanding Eq.~\eqref{dp1} to linear order yields
\begin{equation}\label{dp2}
	\frac{\text{d}p_{\mu}^{~}}{\text{d}\lambda}=v^{\alpha,(1)}_{~}\Gamma^{\beta,(0)}_{\alpha\mu}p_{\beta}^{~}-p^{\alpha}_{~}p^{\beta}_{~}\partial_{\mu}^{~}g_{\alpha\beta}^{(1)}+2p^{\alpha}_{~}p^{\beta}_{~}\Gamma^{\rho,(0)}_{\mu\alpha}g_{\rho\beta}^{(1)}+3p^{\alpha}_{~}p^{\beta}_{~}\Gamma^{\rho,(1)}_{\mu\alpha}g_{\rho\beta}^{(0)}.
\end{equation}
The first-order perturbations of the relevant kinematic and geometric quantities are given by
\begin{subequations}
	\begin{eqnarray}
		v^{\mu,(1)}_{~}
		\!\!&\!=\!&\!\!
		-2g^{\mu\alpha,(0)}_{~}g_{\alpha\beta}^{(1)}p^{\beta}_{~}+g^{\mu\alpha,(0)}_{~}q_{\alpha\beta}^{(1)}p^{\beta}_{~},\\
		\Gamma^{\lambda,(1)}_{\mu\nu}
		\!\!&\!=\!&\!\!
		-g^{\lambda\alpha,(0)}_{~}q_{\alpha\beta}^{(1)}\Gamma_{\mu\nu}^{\beta,(0)}+g^{\lambda\rho,(0)}_{~}\partial^{~}_{(\mu}q^{(1)}_{\nu)\rho}-\frac{1}{2}g^{\lambda\rho,(0)}_{~}\partial_{\rho}^{~}q_{\mu\nu}^{(1)}\,,\\
		(q^{-1}_{~})^{\mu\nu,(1)}_{~}
		\!\!&\!=\!&\!\!
		-g^{\mu\alpha,(0)}_{~}g^{\nu\beta,(0)}_{~}q_{\alpha\beta}^{(1)}\,,\\
		g^{\mu\nu,(1)}_{~}
		\!\!&\!=\!&\!\!
		-g^{\mu\alpha,(0)}_{~}g^{\nu\beta,(0)}_{~}g_{\alpha\beta}^{(1)}\,.
	\end{eqnarray}
\end{subequations}
Inserting these relations into Eq.~\eqref{dp2}, one can obtain
\begin{equation}
	\frac{\text{d}p_{\mu}^{~}}{\text{d}\lambda}=(q_{\beta\rho}^{(1)}-2g_{\beta\rho}^{(1)})g^{\sigma\rho,(0)}_{~}\partial_{\mu}g_{\alpha\sigma}^{(0)}p^{\alpha}_{~}p^{\beta}_{~}+4\Gamma^{\rho,(0)}_{\mu\alpha}(g_{\beta\rho}^{(1)}-q_{\beta\rho}^{(1)})p^{\alpha}_{~}p^{\beta}_{~}+\frac{1}{2}(3\partial_{\mu}^{~}q^{(1)}_{\alpha\beta}-2\partial_{\mu}^{~}g^{(1)}_{\alpha\beta})p^{\alpha}_{~}p^{\beta}_{~}.
\end{equation}
This implies that a component  $p_{\kappa}^{~}$ of the momentum covector can be a conserved quantity of the motion, provided that the spacetime metric and affine metric satisfy
\begin{subequations}
	\begin{eqnarray}
		\partial_{\kappa}^{~}g_{\mu\nu}^{(0)}=0,\\
		8\Gamma^{\alpha,(0)}_{\kappa(\mu}g^{(1)}_{\nu)\alpha}-8\Gamma^{\alpha,(0)}_{\kappa(\mu}q^{(1)}_{\nu)\alpha}-2\partial_{\kappa}^{~}g^{(1)}_{\mu\nu}+3\partial_{\kappa}^{~}q^{(1)}_{\mu\nu}=0.\label{Kc1}
	\end{eqnarray}
\end{subequations}
The affine Killing vector associated with the momentum covector $p_{\kappa}^{~}$ is governed by the affine Killing equation,
\begin{equation}
	\nabla^{(\Gamma)}_{(\mu}K_{\nu)}^{~_{~}}=0.
\end{equation}
In analogy to the metric expansion, we can perturbatively expand $K_{\mu}$ as
\begin{equation}
	K_{\mu}^{~}=K_{\mu}^{(0)}+K_{\mu}^{(1)}+\mathcal{O}(\epsilon^{2}_{~}).
\end{equation}
Since nonmetricity does not emerge at zeroth order in $\epsilon$, $K_{\mu}^{(0)}$ is determined solely by the metric-induced correction. Therefore, it readily obtained from the standard Killing equation in the metric formalism, i.e.,
\begin{equation}
	\nabla^{(g)}_{(\mu}K_{\nu)}^{~_{~}}=0.
\end{equation}
This indicates that $K_{\mu}^{(0)}$ depends solely on the isometries of the background spacetime, where $g_{\mu\nu}^{(0)}=q_{\mu\nu}^{(0)}$. Specifically, we have
\begin{equation}
	\partial_{\kappa}^{~}g_{\mu\nu}^{(0)}=\partial_{\kappa}^{~}q_{\mu\nu}^{(0)}=0~~~\text{with}~~~K_{~}^{\mu,(0)}=\delta^{\mu}_{\kappa}.
\end{equation}

The first-order correction $K_{\mu}^{(1)}$ is governed by the following linear perturbation equation,
\begin{equation}
	\partial_{(\mu}^{~}K_{\nu)}^{(1)}+g^{\kappa\kappa,(0)}_{~}q_{\kappa\kappa}^{(1)}\delta^{\kappa}_{(\mu}\partial_{\nu)}^{~}g_{\kappa\kappa}^{(0)}-\delta^{\kappa}_{(\mu}\partial_{\nu)}^{~}q_{\kappa\kappa}^{(1)}+\frac{1}{2}\partial_{\kappa}^{~}q_{\mu\nu}^{(1)}-\Gamma^{\alpha,(0)}_{\mu\nu}K_{\alpha}^{(1)}=0,
\end{equation}
where we have used $K_{\mu}^{(0)}=\delta^{\kappa}_{\mu}g_{\kappa\kappa}^{(0)}$ along with the diagonal form of both metrics. Assuming $K_{\mu}^{(1)}=\delta^{\kappa}_{\mu}f(x^{\mu}_{~})$, the linear perturbation equation then reduces to
\begin{subequations}\label{Kc2}
	\begin{eqnarray}
		\mu\neq\kappa,~\nu\neq\kappa
		\!\!&\!:\!&\!\!
		~~~\partial_{\kappa}^{~}q_{\mu\nu}^{(1)}=0,\\
		\mu\neq\kappa,~\nu=\kappa
		\!\!&\!:\!&\!\!
		~~~\partial_{\mu}^{~}(g^{\kappa\kappa,(0)}_{~}f)-\partial_{\mu}^{~}(g^{\kappa\kappa,(0)}_{~}q_{\kappa\kappa}^{(1)})=0,\\
		\mu=\kappa,~\nu=\kappa
		\!\!&\!:\!&\!\!
		~~~2\partial_{\kappa}^{~}f-\partial_{\kappa}^{~}q_{\kappa\kappa}^{(1)}=0.
	\end{eqnarray}
\end{subequations}
Furthermore, Eq.~\eqref{Kc1} under this assumption becomes
\begin{equation}
	4g^{\kappa\kappa,(0)}_{~}(g_{\kappa\kappa}^{(1)}-q_{\kappa\kappa}^{(1)})\delta_{(\mu}^{\kappa}\partial_{\nu)}^{~}g_{\kappa\kappa}^{(0)}-4g^{\alpha\beta,(0)}_{~}\delta^{\kappa}_{(\mu}g_{\nu)\alpha}^{(1)}\partial_{\beta}^{~}g_{\kappa\kappa}^{(0)}+4g^{\alpha\beta,(0)}_{~}\delta^{\kappa}_{(\mu}q^{(1)}_{\nu)\alpha}\partial_{\beta}^{~}g_{\kappa\kappa}^{(0)}-2\partial_{\kappa}^{~}g_{\mu\nu}^{(1)}+3\partial_{\kappa}^{~}q_{\mu\nu}^{(1)}=0.
\end{equation}
Straightforward algebraic manipulation yields
\begin{equation}
	3\partial_{\kappa}^{~}q_{\mu\nu}^{(1)}-2\partial_{\kappa}^{~}g_{\mu\nu}^{(1)}=0.
\end{equation}
This implies that if the spacetime preserves the isometry up to first order, namely $\partial_{\kappa}^{~}(q_{\mu\nu}^{(0)}+q_{\mu\nu}^{(1)})=\partial_{\kappa}^{~}(g_{\mu\nu}^{(0)}+g_{\mu\nu}^{(1)})=0$, there is a conserved quantity $p_{\kappa}^{~}$ along the particle trajectory. Moreover, together with Eq.~\eqref{Kc2}, the affine Killing vector of the quantity $p_{\kappa}^{~}$ satisfies $f=q_{\kappa\kappa}^{(1)}$. Given the metric solutions~\eqref{gqmetric1}, one can identify two constants of motion, $p_{t}^{~}$ and $p_{\varphi}^{~}$, along the null trajectory. The timelike affine Killing vector associated with $p_{t}^{~}$ then reads
\begin{equation}
	T^{\mu}_{~}=\delta^{\mu}_{t}\big[1+g^{tt,(0)}_{~}(q_{tt}^{(1)}-g_{tt}^{(1)})+\mathcal{O}(\epsilon^{2}_{~})\big].
\end{equation}
Similarly, the rotational affine Killing vector corresponding to $p_{\varphi}^{~}$ is given by
\begin{equation}
	S^{\mu}_{~}=\delta^{\mu}_{\varphi}\big(1+g^{\varphi\varphi,(0)}_{~}q_{\varphi\varphi}^{(1)}+\mathcal{O}(\epsilon^{2}_{~})\big).
\end{equation}
As expected, the standard GR results are recovered in the absence of nonmetricity.

\section{Nonmetricity-induced expansion of circular orbits}\label{sec4}

We now consider null trajectories around the black hole confined to the plane $\theta=\theta_{0}^{~}$. The equation of motion is given by the modified Hamilton-Jacobi equation~\eqref{HJe1} with $m=0$. With the relation~\eqref{vpt1}, it can be expressed as
\begin{equation}\label{ge1}
    g_{\mu\alpha}^{~}g_{\nu\beta}^{~}(q^{-1}_{~})^{\alpha\beta}_{~}v^{\mu}_{~}v^{\nu}_{~}=0.
\end{equation}
As established in the previous section, the spacetime symmetries provide two conserved quantities along the null trajectory, namely $p_{t}^{~}$ and $p_{\varphi}^{~}$. They are related to the corresponding affine Killing vectors through
\begin{subequations}
	\begin{eqnarray}\label{ce1}
		p_{t}^{~}
		\!\!&\!=\!&\!\!
		T_{\alpha}^{~}p^{\alpha}_{~}
		=T_{\alpha}^{~}g_{\beta\rho}^{~}(q^{-1}_{~})^{\alpha\beta}_{~}\frac{\text{d}x^{\rho}_{~}}{\text{d}\lambda}
		,\\
		p_{\varphi}^{~}
		\!\!&\!=\!&\!\!
		S_{\alpha}^{~}p^{\alpha}_{~}
		=S_{\alpha}^{~}g_{\beta\rho}^{~}(q^{-1}_{~})^{\alpha\beta}_{~}\frac{\text{d}x^{\rho}_{~}}{\text{d}\lambda}
		.\label{ce2}
	\end{eqnarray}
\end{subequations}
Substituting Eqs.~\eqref{ce1} and \eqref{ce2} into the null condition~\eqref{ge1}, we obtain the differential equation governing the orbit shape for the null trajectory:
\begin{equation}\label{rphic1}
	(q^{-1}_{~})^{\varphi\varphi}_{~}g_{\varphi\varphi}^{2}\bigg[\Big(\frac{S_{\varphi}^{~}}{T_{t}^{~}}\Big)^{\!2}_{~}\Big(\frac{p_{t}^{~}}{p_{\varphi}^{~}}\Big)^{\!2}_{~}\frac{(q^{-1}_{~})^{\varphi\varphi}_{~}}{(q^{-1}_{~})^{tt}_{~}}+1\bigg]\text{d}\varphi^{2}_{~}
	=-g_{rr}^{2}(q^{-1}_{~})^{rr}_{~}\text{d}r^{2}_{~}.
\end{equation}
Substituting Eq.~\eqref{ce2} into Eq.~\eqref{rphic1}, the radial equation of motion is found to be 
\begin{equation}
	\Big(\frac{\text{d}r}{\text{d}\lambda}\Big)^{\!2}_{~}
	=-\frac{1}{g_{rr}^{2}}\frac{1}{(q^{-1}_{~})^{rr}_{~}}\frac{1}{(q^{-1}_{~})^{\varphi\varphi}_{~}}\bigg[\Big(\frac{p_{t}^{~}}{T_{t}^{~}}\Big)^{\!2}_{~}\frac{(q^{-1}_{~})^{\varphi\varphi}_{~}}{(q^{-1}_{~})^{tt}_{~}}+\Big(\frac{p_{\varphi}^{~}}{S_{\varphi}^{~}}\Big)^{\!2}_{~}\bigg].
\end{equation}
Introducing a redefined radial coordinate $r\rightarrow r'=\!-\!\int\!\sqrt{-(q^{-1}_{~})^{rr}_{~}(q^{-1}_{~})^{tt}_{~}}\,g_{rr}^{~}T_{t}^{~}\text{d}r$, the radial equation can be rewritten in canonical form
\begin{equation}\label{ge2}
	\Big(\frac{\text{d}r'}{\text{d}\lambda'}\Big)^{\!2}_{~}=\frac{1}{b^{2}_{~}}-V_{\text{eff}}^{~}(r'),
\end{equation}
where $\lambda'=p_{\varphi}^{~}\lambda$ is the rescaled affine parameter along the trajectory, $b=p_{\varphi}^{~}/p_{t}^{~}$ is the impact parameter, and $V_{\text{eff}}^{~}$ denotes the effective potential. At leading order, the coordinate transformation reduces to the identity mapping, i.e., $r'= r$. Then, Eq.~\eqref{ge2} successfully reproduces the standard radial geodesic equation for a Schwarzschild black hole:
\begin{equation}
	\Big(\frac{\text{d}r}{\text{d}\lambda'}\Big)^{\!2}_{~}=\frac{1}{b^{2}_{~}}-V_{\text{eff}}^{(0)},
\end{equation} 
where the leading-order effective potential $V_{\text{eff}}^{(0)}$ is given by
\begin{equation}
	V_{\text{eff}}^{(0)}=\Big(1-\frac{2GM}{r}\Big)\frac{1}{r^{2}_{~}\sin^{2}_{~}\theta_{0}^{~}}.
\end{equation}
At first order $\sim\epsilon$, the correction to the effective potential is expressed as
\begin{equation}\label{LVeff1}
	V_{\text{eff}}^{(1)}=\Big(\!-q_{tt}^{(1)}+\frac{g_{tt}^{(0)}q_{\varphi\varphi}^{(1)}}{r^{2}_{~}\sin^{2}_{~}\theta_{0}^{~}}\Big)\frac{1}{r^{2}_{~}\sin^{2}_{~}\theta_{0}^{~}}.
\end{equation}
Note that although no explicit $g_{tt}^{(1)}$ contribution appears on the right-hand side, this does not prevent recovering the purely metric-induced result obtained in the original EiBI scenario~\cite{Lin:2026nfm}. Indeed, if the matter field is decoupled from the affine connection, the modified Hamilton-Jacobi equation~\eqref{HJe1} reduces to its standard metric form. In this limit, the combination in parentheses above simplifies to $-g_{tt}^{(1)}$, which is precisely the metric-induced correction. To separate the correction induced by the matter-connection coupling, it is convenient to decompose $q_{\mu\nu}^{(1)}$ through its defining relation~\eqref{qd1}, i.e., $q_{\mu\nu}^{(1)}$= $g_{\mu\nu}^{(1)}+\frac{1}{M_{\text{BI}}^{2}}R_{\mu\nu}^{(0)}$. Accordingly, the curvature-dependent terms directly capture the distinct nonmetricity signatures discussed below.

\begin{figure}[!htb]
\center{
\includegraphics[width=10cm]{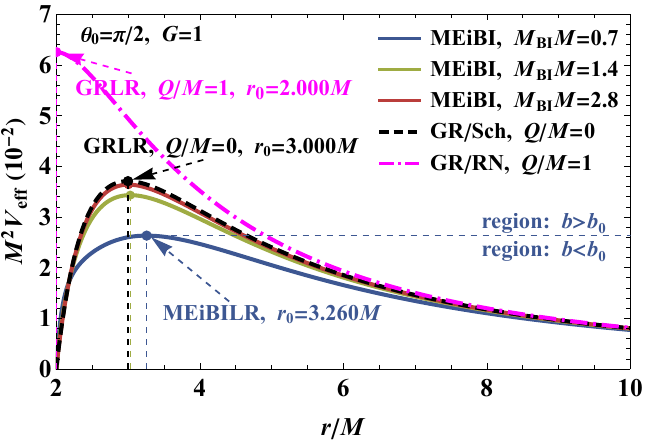}
}
\caption{Effective potential $V_{\text{eff}}$ and light ring radius $r_0$ for null trajectories in mimetic EiBI gravity on the equatorial plane ($\theta_0 = \pi/2$). The solid curves represent the effective potentials for different coupling scales ($M_{\text{BI}}M = 0.7, 1.4, 2.8$), where the photon is coupled to the affine connection. For comparison, the black dashed and magenta dash-dotted curves show the standard GR predictions for Schwarzschild ($Q/M=0$) and extremal Reissner-Nordstr\"om ($Q/M=1$) black holes, respectively. The marked dots indicate the local maxima of the effective potentials, whose radial locations determine the corresponding light ring radii $r_0$.}
\label{IRV}
\end{figure}

A circular null orbit of radius \(r_0\) and impact parameter \(b_0\) is characterized by the simultaneous vanishing of both the radial velocity and the radial acceleration,
\begin{equation}
	\left. \frac{\mathrm{d}r'}{\mathrm{d}\lambda'} \right|_{r_0, b_0} = 0 \quad \text{and} \quad \left. \frac{\mathrm{d}^2 r'}{(\mathrm{d}\lambda')^2} \right|_{r_0, b_0} = 0,
\end{equation}
which corresponds to an extremum of the effective potential, satisfying $V_{\text{eff}}(r_0) = 1/b_0^2$ and $\left.\partial_r V_{\text{eff}}\right|_{r_0} = 0$. In terms of the metric components and affine Killing vectors, these conditions translate explicitly into
\begin{subequations}
	\label{eq:circular_conditions}
	\begin{align}
		\left. \sqrt{-\frac{(q^{-1})^{\varphi\varphi}}{(q^{-1})^{tt}}} \frac{S_\varphi}{T_t} \right|_{r_0} &= b_0, \label{eq:b0_condition} \\
		\left. \partial_r \left[ \frac{(q^{-1})^{tt}}{(q^{-1})^{\varphi\varphi}} \frac{T_t^2}{S_\varphi^2} \right] \right|_{r_0} &= 0. \label{eq:r0_condition}
	\end{align}
\end{subequations}
When this circular orbit is dynamically unstable, satisfying the condition $\left.\partial_r^2 V_{\text{eff}}\right|_{r_0} < 0$ (corresponding to a local maximum of the potential), $r_0$ represents the radius of the photon sphere, and $b_0$ defines the critical impact parameter governing the apparent boundary of the black hole shadow. As illustrated in Fig.~\ref{IRV}, this potential barrier naturally divides the incoming null trajectories into three distinct classes. Photons with $b > b_0$ encounter a radial turning point and are scattered back to infinity. Photons with $b < b_0$ overcome the potential barrier and are captured, plunging across the event horizon. At the critical threshold $b = b_0$, photons asymptotically spiral towards the unstable light ring at $r = r_0$.

In the presence of nonvanishing Born-Infeld corrections, the light ring radius in mimetic EiBI gravity is enlarged compared to its GR counterpart, as indicated by the solid curves. This behavior stands in sharp contrast to that of a Reissner-Nordstr\"om (RN) black hole in GR, where the light ring radius shrinks as the electric charge increases (as shown by the magenta dash-dotted curve). As discussed above, this distinctive feature originates from the last two terms in Eq.~\eqref{LVeff1}. A similar phenomenon occurs in the original EiBI gravity~\cite{Lin:2026nfm}, and may therefore be regarded as a robust manifestation of nonmetricity. Note that, hereafter, we employ fitting functions that incorporate both the large-distance and near-horizon asymptotics of the perturbative solutions [Eqs.~\eqref{lpe1}, \eqref{lpe2}, and \eqref{lpe3}], rather than relying solely on the large-distance expansions in Eq.~\eqref{gqmetric1}. This ensures that our numerical analysis reliably covers the entire exterior domain, within the regime of validity of the perturbative expansion.

We now consider the trajectory of a massive particle around the black hole, confined to the plane $\theta=\theta_{0}^{~}$. Setting $m=1$ without loss of generality, the timelike trajectory satisfies the normalization condition
\begin{equation}
	g_{\mu\alpha}^{~}g_{\nu\beta}^{~}(q^{-1}_{~})^{\alpha\beta}_{~}v^{\mu}_{~}v^{\nu}_{~}=-m^{2}_{~}=-1.
\end{equation}
Using Eq.~\eqref{ce1}, the radial equation governing the massive particle can be written as
\begin{equation}
	\Big(\frac{\text{d}r'}{\text{d}\lambda'}\Big)^{\!2}_{~}
	=\frac{1}{b^{2}_{~}}
	+\frac{(q^{-1}_{~})^{tt}_{~}}{(q^{-1}_{~})^{\varphi\varphi}_{~}}\Big(\frac{T_{t}^{~}}{S_{\varphi}^{~}}\Big)^{\!2}_{~}
	+g_{rr}^{2}(q^{-1}_{~})^{rr}_{~}(q^{-1}_{~})^{tt}_{~}\Big(\frac{T_{t}^{~}}{p_{\varphi}^{~}}\Big)^{\!2}_{~}.
\end{equation}
At leading order, this equation yields the standard GR effective potential $\tilde{V}_{\text{eff}}^{(0)}$ for massive particles. At first order $\sim\epsilon$, the first-order correction $\tilde{V}_{\text{eff}}^{(1)}$ is given by
\begin{equation}\label{MVeff1}
	\tilde{V}_{\text{eff}}^{(1)}
	=\Big(\!-q_{tt}^{(1)}+\frac{g_{tt}^{(0)}q_{\varphi\varphi}^{(1)}}{r^{2}_{~}\sin^{2}_{~}\theta_{0}^{~}}\Big)\frac{1}{r^{2}_{~}\sin^{2}_{~}\theta_{0}^{~}}
	+\big(2g_{rr}^{(1)}g_{tt}^{(0)}-g_{tt}^{(0)}q_{rr}^{(1)}+g_{rr}^{(0)}q_{tt}^{(1)}\big)\frac{1}{p_{\varphi}^{2}}.
\end{equation}
In analogy to the null case, a circular orbit for a massive particle requires $\frac{\text{d}r'}{\text{d}\lambda'}|_{r_{p}'}\!\!=\!0$ and $\frac{\text{d}^{2}_{~}r'}{(\text{d}\lambda')^{2}_{~}}|_{r_{p}'}\!\!=\!0$, where $r_{p}'$ denotes the radius of the circular orbit determined by $p_{\varphi}^{~}$ and $b_{p}^{~}$. Such an orbit is dynamically stable if it corresponds to a local minimum of the effective potential, $\partial_{r'}^{2}\tilde{V}_{\text{eff}}^{~}|_{r_{p}',b_{p}^{~}}\!\!>0$, while the innermost stable circular orbit (ISCO) is defined by the marginal stability condition, $\left.\partial_{r'}^2 \tilde{V}_{\text{eff}}\right|_{\text{ISCO}} = 0$.

\begin{figure}[!htb]
	\center{
		\includegraphics[width=10cm]{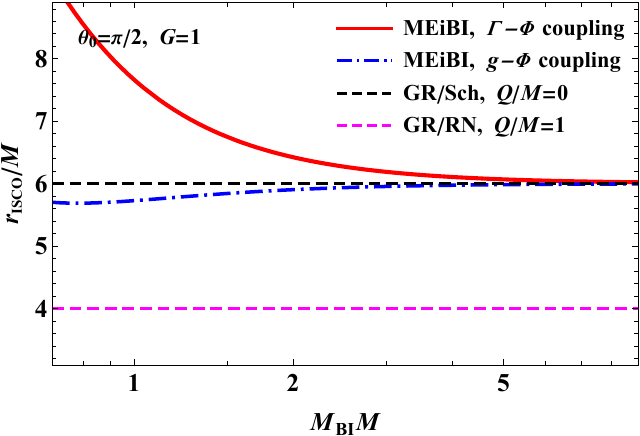}
	}
\caption{Innermost stable circular orbit radius $r_{\text{ISCO}}/M$ as a function of the dimensionless Born-Infeld parameter $M_{\text{BI}}M$ on the equatorial plane ($\theta_0 = \pi/2$). The red solid curve illustrates the numerical results in the presence of the nonminimal coupling between the affine connection $\Gamma$ and the matter field $\Phi$. For comparison, the blue dash-dotted curve corresponds to the minimal coupling scenario ($g$--$\Phi$), where only the metric-induced correction is present. The black and magenta dashed horizontal lines represent the standard GR baselines for Schwarzschild ($Q/M=0$) and extremal RN ($Q/M=1$) black holes, respectively.}
	\label{ISCOV}
\end{figure}

Our numerical results reveal that the correction in Eq.~\eqref{MVeff1} induces an outward displacement of massive particle orbits. In particular, the ISCO radius is enlarged compared to its GR counterpart for any finite Born-Infeld scale $M_{\text{BI}}^{~}$ (see Fig.~\ref{ISCOV}). Since the nonmetricity contributions are suppressed by $1/M_{\text{BI}}^{2}$ [see Eq.~\eqref{gqmetric1}], this outward shift decreases as $M_{\text{BI}}^{~}$ increases, and the ISCO radius approaches its GR value in the limit $M_{\text{BI}}^{~}\rightarrow\infty$. Crucially, this orbital expansion is fundamentally driven by the coupling between the affine connection  $\Gamma$ and the matter field $\Phi$. To substantiate this claim, we evaluate the ISCO radius as a function of $M_{\text{BI}}^{~}M$ in the benchmark scenario where only the metric-induced correction is retained (i.e., minimal coupling to the spacetime metric $g$). As demonstrated in Fig.~\ref{ISCOV}, the purely metric-induced correction acts as an effective charge, causing the ISCO to shrink inward (analogous to the charged RN black hole in GR). Consequently, the outward displacement of the ISCO serves as an unambiguous observational signature of the nonmetricity ($\Gamma$--$\Phi$) coupling.

\section{Optical appearance and observational detectability}\label{sec5}

In this section, we investigate how the enlargement of the light ring leaves observational imprints on the optical appearance of the black hole, utilizing the backward ray-tracing method. The null trajectories are described by the modified Hamilton-Jacobi equation~\eqref{HJe1}, which serves as a representative phenomenological model for the nonmetricity corrections. 

We consider an optically and geometrically thin accretion disk lying in the equatorial plane ($\theta_0=\pi/2$). Neglecting the gravitational backreaction of the disk as well as nonminimal radiation couplings in the emitting plasma, we employ the three representative static emission profiles proposed in Ref.~\cite{Gralla:2019xty}.  The inner edges of these toy models terminate at the event horizon, the light ring, and the ISCO, respectively. By ray-tracing these profiles to a distant observer, we can explore the signatures of nonmetricity on the observed shadow, photon rings, and lensed rings in mimetic EiBI gravity. For comparison, the corresponding optical appearances of Schwarzschild and RN black holes in GR are also presented.

\begin{figure}[!htb]
\center{
\includegraphics[width=1\textwidth]{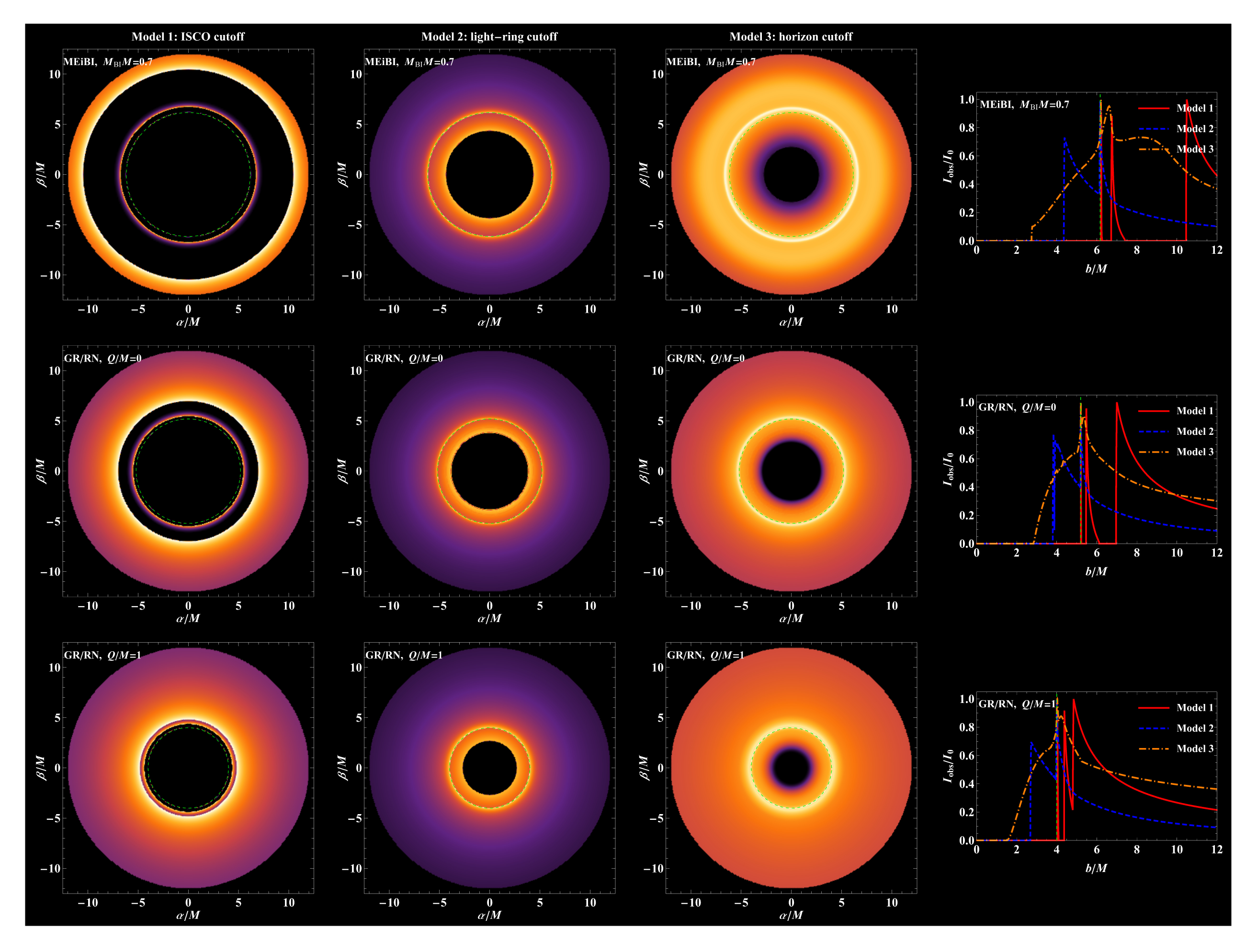}
}
\caption{Optical appearances of the black hole and the corresponding observed bolometric intensity profiles for the three emission models in Ref.~\cite{Gralla:2019xty}. The columns from left to right display the disk emission truncated at the ISCO (Model 1), the light ring (Model 2), and the event horizon (Model 3). In each panel, the green dashed circle delineates the photon ring boundary on the observer's screen, with the rightmost column presenting the corresponding radial profiles of the observed bolometric intensity. To illustrate the nonmetricity-induced enlargement of the shadow and photon ring, we set $M_{\text{BI}}M = 0.7$ for the mimetic EiBI black hole in the top row. The middle and bottom rows show the corresponding GR baselines for Schwarzschild ($Q/M = 0$) and extremal RN ($Q/M = 1$) black holes for comparison. We have set $G = 1$.
}
\label{OA}
\end{figure}

As shown in Fig.~\ref{OA}, the radial intensity distribution of the optical appearance depends sensitively on the location of the disk's inner boundary. In the ISCO cutoff model, an annular dark gap appears between the highly lensed inner rings and the outer direct emission, owing to the absence of disk radiation inside the ISCO. Moving radially outward from the center, the observed image decomposes into three distinct components: the photon ring, the lensing ring, and the direct emission, classified by the number of times the light rays intersect the accretion disk. In contrast, both the light ring and horizon cutoff models produce a prominent lensing ring tightly concentrated near the photon ring. The horizon cutoff model, however, exhibits a smoother central brightness depression (an extended inner shadow) and a broader overall intensity profile, reflecting emitting material that extends continuously down to the event horizon.

It is worth noting that the sharp spikes in the radial profiles partially stem from the idealized, step-like emissivity cutoffs and would naturally be smoothed out in realistic accretion flows with continuous transitions. Nevertheless, a robust geometric trend emerges: for any fixed value of $M_{\text{BI}}^{~}M$, the photon ring and the surrounding brightness structures are systematically displaced outward in mimetic EiBI gravity, whereas in the RN spacetime they contract inward as the charge $Q/M$ increases. Thus, while electric charge induces a contraction of the optical appearance, the nonmetricity correction drives an anomalous expansion. Crucially, the persistence of this expansion across all three emissivity models indicates that it originates in the modified photon trajectories rather than in an astrophysical artifact associated with the disk's inner boundary. Consequently, an observed shadow size characterized by a critical impact parameter $b_{0}^{~}/M$ exceeding the standard Schwarzschild baseline provides a smoking-gun observational signature of the mimetic EiBI-type nonmetricity.

However, higher-order images (the lensing and photon rings) suffer from exponential demagnification~\cite{Gralla:2019xty}, posing severe challenges for direct observational detection. We therefore focus on the radial displacement of the inner edge of the direct emission, defined as $\delta b_{\text{ed}}^{~}(M,M_{\text{BI}}^{~})=b_{\text{ed}}^{\text{obs}}-b_{\text{ed}}^{\text{GR}}$, where $b_{\text{ed}}^{\text{obs}}$ is the screen radius inferred from observations and $b_{\text{ed}}^{\text{GR}}$ is the Schwarzschild prediction determined by the black hole mass. For a source located at distance $D$, this spatial displacement translates into a shift in the angular diameter, $\delta\theta_{\text{ed}}^{~}=2\delta b_{\text{ed}}^{~}/D$. Accounting for the finite angular resolution $\theta_{\text{res}}^{~}$ of an observational facility (such as the EHT),  a primary resolvability criterion to distinguish mimetic EiBI gravity from GR is $\delta\theta_{\text{ed}}^{~}\geq\theta_{\text{res}}^{~}$.  In addition, we introduce a secondary detectability criterion, $\theta_{\text{ed}}^{\text{obs}}\geq\theta_{\text{res}}^{~}$, for scenarios where the GR prediction remains unresolved ($\theta_{\text{ed}}^{\text{GR}}<\theta_{\text{res}}^{~}$).  This condition captures cases where the nonmetricity-induced expansion elevates an otherwise inaccessible image feature above the instrumental detection threshold.

We clarify that the quantitative difference $b_{\text{ed}}^{\text{obs}}-b_{\text{ed}}^{\text{RN}}$ does not serve as the primary observational diagnostic. Our principal objective is to test whether a significant outward displacement relative to the neutral Schwarzschild baseline is present. The detection of such an anomalous expansion would provide a compelling observational signature of nonmetricity. Furthermore, identifying this outward displacement enables one to constrain the observationally accessible parameter space of $M_{\text{BI}}^{~}$. This accessible range is inherently source-dependent. For a given instrumental angular resolution, the observable angular shift scales with the black hole's angular gravitational scale  $GM/(c^{2}_{~}D)$, as well as the dimensionless displacement of the direct emission edge. Utilizing the measured masses and distances of 12 supermassive black hole candidates compiled in Ref.~\cite{Zhang:2024owe}, we forecast the resolution-based sensitivity limits on $M_{\text{BI}}^{~}$ for current and planned very-long baseline interferometry (VLBI) facilities, specifically the EHT, ngEHT, and BHEX~\cite{EventHorizonTelescope:2019dse,EventHorizonTelescope:2019ths,EventHorizonTelescope:2019ggy,EventHorizonTelescope:2022wkp,EventHorizonTelescope:2022wok,Doeleman:2023kzg,Johnson:2023ynn,Johnson:2024ttr}.

\begin{figure}[!htb]
\center{
\includegraphics[width=10cm]{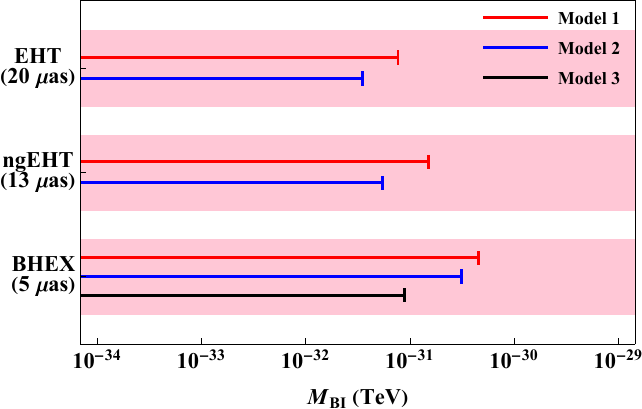}
}
\caption{Most optimistic detectable upper bounds on $M_{\text{BI}}$ inferred from the 12 supermassive black hole candidates for the EHT ($20\,\mu\text{as}$), ngEHT ($13\,\mu\text{as}$), and BHEX ($5\,\mu\text{as}$). The horizontal line segments delineate the detectable parameter space ($M_{\text{BI}} \le M_{\text{BI}}^{\max}$) for the ISCO cutoff (Model 1, red), light ring cutoff (Model 2, blue), and horizon cutoff (Model 3, black) models, respectively. Note that Model 3 is omitted for the EHT and ngEHT because probing the horizon cutoff at these coarser resolutions would require entering the nonperturbative regime where linear perturbation theory breaks down.}
\label{DR}
\end{figure}

As shown in Fig.~\ref{DR}, BHEX provides a substantially broader detectable parameter space for $M_{\text{BI}}^{~}$ than the other two facilities, owing to its superior angular resolution. The sensitivity range constrained by the light ring cutoff model expands dramatically at the BHEX resolution ($\theta_{\text{res}}^{~}\sim5\,\mu\text{as}$), whereas the ISCO cutoff model offers wider coverage at the coarser resolutions typical of ground-based arrays ($\theta_{\text{res}}^{~}\gtrsim5\,\mu\text{as}$). This disparity reflects the differing scaling behaviors of the nonmetricity corrections to the ISCO and light ring radii with respect to $M_{\text{BI}}^{~}$. Conversely, producing a detectable imprint on the event horizon feature demands an extremely small $M_{\text{BI}}^{~}$. In this strong-coupling regime, the linear perturbation theory breaks down, preventing us from numerically evaluating the horizon cutoff model for the EHT and ngEHT.

The most optimistic sensitivity reach is achieved by the light ring cutoff model for BHEX, yielding an accessible upper limit of $M_{\text{BI}}^{~}\lesssim10^{-30}_{~}\,\text{TeV}$. Nevertheless, this threshold lies roughly twelve orders of magnitude below the terrestrial lower bounds established by collider experiments, such as the LHC constraint $M_{\text{BI}}^{~}\gtrsim10^{-18}_{~}\,\text{TeV}$~\cite{BeltranJimenez:2021oaq,Ilisie:2022mgp}. This vast disparity arises because the $\Gamma$--$\Phi$ nonmetricity correction is naturally suppressed in vacuum and decays steeply with increasing $M_{\text{BI}}^{~}M$ (see Fig.~\ref{ISCOV}). The masses of supermassive black holes further suppress the sensitivity to $M_{\text{BI}}^{~}$. Consequently, the predicted expansion of the optical appearance is unlikely to be resolved by the EHT, ngEHT, or BHEX within the parameter space permitted by particle physics constraints. In addition, the parameter domain required for instrumental detectability borders the limit of validity of the low-curvature expansion. A fully nonperturbative treatment, or the inclusion of higher-order Born-Infeld corrections, will therefore be indispensable for determining whether nonlinear gravitational effects can amplify the observational signatures and extend the sensitivity reach to larger, physically viable values of $M_{\text{BI}}^{~}$.

\section{Conclusion and discussion}\label{sec6}

Recent work~\cite{Lin:2026nfm} demonstrated that the coupling between matter and the affine connection in EiBI gravity can induce an overall enlargement of a black hole's optical appearance, providing a distinctive observational signature of nonmetricity. In the standard EiBI formulation, however, nonmetricity is strictly sourced by external matter fields, such as the electromagnetic field of a charged black hole. In vacuum, the affine metric coincides identically with the spacetime metric $g$, causing the affine connection to reduce to the Levi-Civita connection and recovering GR with an effective cosmological constant. Consequently, this geometric expansion is entirely absent for neutral vacuum black holes, severely limiting the observational testability of this signature in realistic astrophysical environments. In this paper, we have demonstrated that such a nonmetricity-induced expansion persists for neutral, vacuum black holes within the framework of mimetic EiBI gravity.

Within the framework of mimetic EiBI gravity~\cite{Bouhmadi-Lopez:2017lbx}, the mimetic scalar degree of freedom naturally generates an effective matter component. Using the modified field equations~\eqref{feq3}, we have shown that the affine metric $q$ does not coincide with the spacetime metric $g$, even in vacuum. Consequently, the theory admits nontrivial Born-Infeld modifications to the standard Schwarzschild geometry. Under the low-curvature approximation, we formulated the linear perturbation equations and analytically obtained the leading-order corrections to the metrics [see Eq.~\eqref{gqmetric1}] in the large-distance expansion. 

Furthermore, we investigated a representative coupling between a test scalar field $\Phi$
and the affine connection $\Gamma$. Starting from the modified Hamilton-Jacobi equation~\eqref{HJe1}, we derived the effective dispersion relation and formulated Hamilton's canonical equations governing the trajectory, thereby establishing the modified equation of motion within the metric-affine framework. Under the low-curvature expansion, this trajectory cleanly decomposes into the standard GR geodesic equation and a leading-order nonmetricity correction. By solving the affine Killing equations, we identified the joint isometry conditions that the metrics must satisfy to ensure the existence of constants of motion. In particular, we derived the first-order corrections to the affine Killing vectors, confirming that the standard GR Killing fields are smoothly restored at zeroth order.

Applying these perturbative corrections, we systematically investigated the modified particle trajectories. For both massless and massive test particles, the radial effective potentials receive nontrivial modifications wherein the $\Gamma$--$\Phi$ coupling directly imprints the signatures of nonmetricity. As shown in Figs.~\ref{IRV} and \ref{ISCOV}, the radii of both the unstable circular orbit and the stable circular orbit are systematically enlarged in mimetic EiBI gravity. This behavior stands in sharp contrast to that of  RN black holes in GR, where increasing electric charge causes the corresponding orbital radii to shrink inward. Furthermore, our control analysis revealed that retaining only the metric-induced correction shifts the orbital radii below their Schwarzschild baselines, mimicking the effect of an electric charge (see Fig.~\ref{ISCOV}). We therefore concluded that, in close analogy to the original EiBI scenario, the outward enlargement of circular orbits is uniquely driven by the nonminimal $\Gamma$--$\Phi$ coupling.

We further employed ray tracing to evaluate the optical appearance of the black hole. To isolate the impact of nonmetricity on distinct image components, we modeled an optically and geometrically thin accretion disk. Frequency-dependent radiative mechanisms, such as thermal synchrotron, nonthermal power-law, and monochromatic emissions~\cite{Pandya:2016qfh,Dexter:2016cdk}, were not incorporated in the present analysis. We stress, however, that precision comparisons with horizon-scale observations will ultimately necessitate plasma-informed emission models~\cite{Hu:2022sej,Zhang:2023cuw,Hou:2024qqo} and general-relativistic magnetohydrodynamic simulations post-processed via general-relativistic radiative transfer~\cite{EventHorizonTelescope:2019pgp,EventHorizonTelescope:2020tst,Porth:2016rfi,Mizuno:2018lxz,Cruz-Osorio:2021cob,Zhang:2024ddt}. In this work, we adopted the three benchmark emissivity profiles from Ref.~\cite{Gralla:2019xty}, with inner edges located at the ISCO, the light ring, and the horizon, respectively. As illustrated in Fig.~\ref{OA}, the $\Gamma$--$\Phi$ coupling drives an outward shift in the characteristic brightness features, producing an overall expansion of the optical appearance and offering a potential signature of nonmetricity. We note that our ray-tracing calculations were executed using matching functions directly derived from the perturbation equations [i.e., Eqs.~\eqref{lpe1}, \eqref{lpe2}, and \eqref{lpe3}], rather than the asymptotic far-field metric~\eqref{gqmetric1}. By encapsulating both near-horizon and asymptotic asymptotics, these functions guarantee reliable coverage throughout the exterior geometry within the validity of the perturbation theory.

Given the exponential demagnification of higher-order images~\cite{Gralla:2019xty}, we concentrated our observational analysis on the inner edge of the direct emission. To assess detectability, we implemented a dual-criterion strategy: adopting $\delta\theta_{\text{ed}}^{~}\geq\theta_{\text{res}}^{~}$ as the primary resolvability condition to distinguish the signal from GR, supplemented by $\theta_{\text{ed}}^{\text{obs}}\geq\theta_{\text{res}}^{~}$ as a secondary criterion for sources where the corresponding GR feature would otherwise remain unresolved. With the measured masses and distances of 12 supermassive black hole candidates from Ref.~\cite{Zhang:2024owe}, we forecasted the sensitivity limits on $M_{\text{BI}}^{~}$ accessible to current and planned VLBI facilities, including the EHT, ngEHT, and BHEX. Owing to the steep suppression of the nonmetricity corrections with increasing $M_{\text{BI}}^{~}$ and the colossal macroscopic mass scale of supermassive black holes, the detectable parameter space is found to be restricted to $M_{\text{BI}}^{~}\lesssim10^{-30}_{~}\,\text{TeV}$. This threshold sits roughly twelve orders of magnitude below the terrestrial bounds established by the LHC ($M_{\text{BI}}^{~}\gtrsim10^{-18}_{~}\,\text{TeV}$) , indicating that the predicted shadow expansion is unlikely to be resolved within the parameter space compatible with particle physics constraints. Finally, we emphasize that this observationally accessible domain borders the limit of validity of the low-curvature expansion. A fully nonperturbative treatment, or one incorporating higher-order Born-Infeld corrections, will therefore be indispensable to determine whether nonlinear gravitational dynamics can amplify the nonmetricity signatures and extend the observational reach toward higher, physically compelling energy scales.

\section*{Acknowledgements}

This work is supported by the Fundamental Research Funds for the Central Universities (Grants No.~2024IAIS-ZD009, No.~2026CDJZKPT-10) and the National Natural Science Foundation of China (Grants No.~12505057, No.~12505058, No.~12575072, No.~12347101).

\end{document}